\documentclass[secnumarabic,amssymb, nobibnotes, aps, prd]{revtex4-2}
\usepackage{caption,subcaption}
\usepackage{amsmath,amssymb}
\usepackage{graphicx}
\usepackage{multirow}
\usepackage{hyperref}
\usepackage{orcidlink}

\begin{document}

\title{Influence of perturbative QCD correction for strong interaction and colour superconductivity on the structural properties of quark stars}%

\author{Debadri Bhattacharjee$^{1}$\orcidlink{0000-0002-7007-9397}, Il\'idio Lopes$^{2}$\orcidlink{0000-0002-5011-9195} and Pradip Kumar Chattopadhyay$^{1}$\orcidlink{0000-0001-6662-8800}}%
\email{debadriwork@gmail.com, ilidio.lopes@tecnico.ulisboa.pt, pkc\_76@rediffmail.com}
\affiliation{$^{1}$IUCAA Centre for Astronomy Research and Development (ICARD), Department of Physics, Cooch Behar Panchanan Barma University, Vivekananda Street, District: Cooch Behar,  Pin: 736101, West Bengal, India}
\affiliation{$^{2}$Centro de Astrof\'isica e Gravita\c{c}\~ao-CENTRA, Departamento de F\'isica, Instituto Superior T\'ecnico-IST, Universidade de Lisboa-UL, Avenida Rovisco Pais 1, 1049-001 Lisboa, Portugal}
\begin{abstract}
	The emergence of deconfined quark matter and colour superconducting phases in the ultra-dense cores of compact stars represents a fundamental prediction of quantum chromodynamics (QCD) at extreme baryon densities. We investigate the impact of perturbative QCD corrections and colour superconductivity on the equation of state of dense quark matter within a unified interacting quark matter framework. The formalism simultaneously describes the $2SC$, $2SC+s$, and $CFL$ phases, allowing a direct assessment of the roles of the superconducting gap and strange quark mass in determining quark matter stability and its astrophysical manifestations. Stability analysis based on the energy per baryon reveals that colour superconductivity broadens the domain of absolutely stable quark matter, whereas increasing strange quark mass suppresses the stability window. Using the resulting equations of state in compact star structure calculations, we obtain maximum masses of approximately $2\,\mathrm{M_{\odot}}$ for the $2SC$ and $2SC+s$ phases and exceeding $3\,\mathrm{M_{\odot}}$ for the $CFL$ phase. The tidal deformability exhibits characteristic phase-dependent behaviour sensitive to the underlying pairing structure. With surface density corrections, the $2SC$ and $2SC+s$ phases satisfy the GW170817 constraint, $\Lambda_{1.4}=190^{+390}_{-120}$, whereas the $CFL$ phase is strongly disfavoured due to its significantly larger radius. Thus, the $CFL$ phase can support a maximum mass of $3\,\mathrm{M_{\odot}}$, at the expense of consistency with the canonical $1.4\,\mathrm{M_{\odot}}$ tidal constraint. These findings indicate that the combined effects of pQCD corrections and colour superconductivity play a crucial role in determining compact star properties and provide promising avenues for probing the high-density QCD phase diagram through future multimessenger measurements.  
\end{abstract}
\maketitle
\section{Introduction}\label{sec1} 
Understanding the interior structure and composition of compact stars remains one of the most persistent problems in modern astrophysics. In their core, the matter is compressed beyond the supra-nuclear densities under the influence of extreme gravity, creating a physical environment which cannot be directly probed in terrestrial laboratories. Beyond the nuclear saturation density ($n_{0}\sim\,0.16\,fm^{-3}$), the lack of predictions from first principles and dense matter-strong gravity interactions make the determination of the interior equations of state (EoS) ambiguous. However, the intriguing possibility that these extreme conditions could trigger a phase transition from hadronic to quark matter (QM) has offered fresh insights into the fundamental physics of dense matter \cite{Annala,Baym,Most,Lattimer,Bauswein,Haensel}. 

The foundational works \cite{Itoh,Bodmer,Witten} have shown that describing the compact star interior on the basis of QM is one of the most coherent options. Systematic analysis \cite{Farhi} further improved the scenario, hypothesising that the star may exist as hybrid models comprising of quarks enveloped by hadronic layer or as a self-bound QM phase. To achieve a self-bound QM phase in stable equilibrium, Bodmer-Witten hypothesis \cite{Bodmer,Witten} showed that the inclusion of strange quarks are necessary and the resulting structure is termed strange stars (SS). Initially, SSs were described as non-interacting systems through the simple MIT bag model EoS \cite{Chodos,Kettner}. Despite its simple nature, MIT EoS has been successful is explaining the observational aspects from a theoretical standpoint, to a large extent. To realise a more physical scenario, strange quark mass $(m_{s})$ was included into the system and the impact of $m_{s}$ on the gross properties of SSs were investigated \cite{Brilenkov,Paulucci,Lugones1,Perez-Garcia,Madsen}. 

Despite its phenomenological success, the MIT bag model remains inadequate for describing matter under ultra-dense conditions. In the cores of SSs, several complex phenomena, including phase transitions, the onset of colour superconductivity, quasiparticle excitations, and medium interaction effects, can substantially modify the EoS and matter distribution. These features lie beyond the scope of the conventional MIT bag framework. Furthermore, unlike NSs, which are gravitationally bound and possess a minimum mass constraint arising from the vanishing surface density, SSs are self-bound by the strong interaction and can, in principle, exist with arbitrarily small masses \cite{Alcock}. This fundamental distinction provides a potential observational avenue for differentiating SSs from NSs. Consequently, models incorporating strongly interacting quark matter (SIQM) emerge as a more realistic and physically motivated alternative for investigating the properties of ultra-dense compact stars.    

A significant paradigm shift was introduced by Holdom et al. \cite{Holdom}, who demonstrated that incorporating the flavour-dependent backreaction of QM on the QCD vacuum can substantially alter the stability hierarchy of dense matter. Within this framework, the energy per baryon of bulk two-flavor QM, consisting exclusively of $u$ and $d$ quarks (udQM), becomes lower than that of strange quark matter (SQM), suggesting that udQM may represent a more stable phase. Furthermore, when finite-size effects are taken into account, udQM can emerge as the true ground state of baryonic matter at sufficiently large baryon numbers \cite{Holdom}. Motivated by this possibility, Zhang \cite{Zhang} explored the implications of udQM in the context of gravitational-wave (GW) astronomy and proposed an alternative interpretation of the binary merger event GW170817, wherein a $u$-$d$ quark star (udQS) could constitute at least one member of the coalescing system. This development has stimulated extensive theoretical and phenomenological investigations into two-flavour quark matter and compact stars composed thereof \cite{Zhang,Wang,Zhao,Xia,Piotrowski}.

For a realistic description of dense QM, however, the effects of strong interactions cannot be neglected. According to quantum chromodynamics (QCD), the dynamics of strongly interacting matter are governed by quark-quark and quark-gluon interactions, making QCD the fundamental framework for studying matter under extreme conditions such as those prevailing in the early Universe and in the interiors of compact stars. In this regard, interacting quark matter (IQM) has emerged as a compelling candidate for modeling the composition of SSs, particularly in the ultra-dense environments found near their cores. Recent observations from the LIGO-Virgo Collaboration have further motivated investigations of both SSs \cite{Zhou,Burgio,Horvath,Roupas,Kovacs} and two-flavour QSs \cite{Ren,Zhang1,Cao} within the IQM framework.

The IQM approach incorporates corrections arising from perturbative quantum chromodynamics (pQCD), which originate from gluon-mediated interquark interactions \cite{Farhi,Fraga,Fraga1}. In addition, it naturally accommodates colour-superconducting phases of dense QM. At sufficiently high densities, attractive interactions between quarks near the Fermi surface promote the formation of spin-zero Cooper pairs that are antisymmetric in flavour space, leading to colour superconductivity \cite{Alford,Rajagopal,Lugones}. Depending on the quark content, several pairing patterns may emerge. Pairing between $u$ and $d$ quarks gives rise to the two-flavour colour superconducting $(2SC)$ phase, whereas the inclusion of strange quarks may result in more complex paired states such as the $2SC+s$ phase or the colour-flavour-locked $(CFL)$ phase, where all three quark flavours participate in antisymmetric pairing.

Despite their success in describing self-bound compact objects, conventional non-interacting SQM and udQM models based on standard bag model parametrisations encounter significant challenges in explaining the nature of compact stars involved in gravitational-wave (GW) events, particularly the unusually massive secondary component of GW190814 \cite{Abbott2}. Furthermore, the remarkable advances in the LIGO-Virgo-KAGRA detector network have enabled increasingly precise measurements of GW signals, establishing tidal deformability and tidal Love numbers as key observables for probing the EoS of dense matter. In addition, quantities such as the mass ratio and quadrupole moment of the binary components provide powerful constraints on the microscopic properties of matter residing in compact star interiors. The extreme densities and pressures attained during the inspiral and merger phases naturally suggest the presence of SIQM, motivating the exploration of more realistic EoS models that incorporate interquark interactions. 

In this context, compact stars composed of interacting QM, commonly referred to as interacting quark stars (IQSs), have attracted considerable attention. The inclusion of strong interaction effects generally leads to a stiffening of the EoS, thereby enhancing the maximum mass and modifying the tidal response of compact stars. As a result, IQSs offer a promising framework for simultaneously satisfying the stringent mass constraints imposed by GW190814 \cite{Abbott2} and the tidal-deformability bounds inferred from contemporary GW observations (GW170817 \cite{Abbott}). Consequently, IQM-based stellar models have been widely employed to investigate the structure, stability, and multimessenger signatures of compact stars, providing valuable insights into the behaviour of strongly interacting matter under extreme astrophysical conditions \cite{Xie,Pretel,Tangphati,Bombaci}.

The paper is arranged in the following manner: Section~\ref{sec2} addresses the basic thermodynamics and the formation of IQM EoS. Next, we form the parameter space for the present study, in Section~\ref{sec3}, by constraining the colour superconductivity $(\Delta)$ from the evaluation of energy per baryon $(\mathcal{E_{B}})$. The maximum mass-radius relation is obtained in Section~\ref{sec4} and Section~\ref{sec5} is devoted to the determination of tidal parameters along with their finite-surface density corrected values.  Finally, we sum up the key features of the model in Section~\ref{sec6}.
\section{Thermodynamics and Equation of State of Strongly Interacting Quark Matter}\label{sec2}
Following the formulation developed by Alford and Rajagopal \cite{Alford1}, with the inclusion of perturbative QCD (pQCD) corrections, the thermodynamic potential of superconducting quark matter can be written as \cite{Alford2,Weissenborn}
\begin{equation}
		\Omega=-\frac{\xi_{4}}{4\pi^{2}}\mu^{4}
		+\frac{\xi_{4}(1-a_{4})}{4\pi^{2}}\mu^{4}
		-\frac{\xi_{2a}\Delta^{2}-\xi_{2b}m_{s}^{2}}{\pi^{2}}\mu^{2}
		-\frac{\mu_{e}^{4}}{12\pi^{2}}+B_{g},
	\label{eq1}
\end{equation}
where $\mu$ and $\mu_{e}$ represent the quark and electron chemical potentials, respectively. The first two contributions describe the free-quark term and its modification arising from perturbative QCD corrections. The parameter $a_{4}$ phenomenologically accounts for higher-order interaction effects, with $a_{4}=1$ corresponding to the absence of pQCD corrections. The third term incorporates the effects of the finite strange quark mass $m_{s}$ and colour superconductivity, characterised by the pairing gap $\Delta$. The final term, $B_{g}$, represents the difference between the perturbative and non-perturbative vacuum energy densities, commonly referred to as the bag constant. Its magnitude may depend on the flavour composition of the quark matter \cite{Holdom}.

Following the parametrisation introduced by Zhang and Mann \cite{Zhang1}, different choices of the coefficients $(\xi_{4},\xi_{2a},\xi_{2b})$ distinguish the thermodynamic descriptions of the three quark matter phases as:
\begin{equation}
	\begin{aligned}
		(\xi_{4},\xi_{2a},\xi_{2b})=
		\begin{cases}
			\left(
			\left[
			\left(\frac{1}{3}\right)^{4/3}
			+\left(\frac{2}{3}\right)^{4/3}
			\right]^{-3},1,0
			\right),
			& \text{2SC},\\[6pt]
			(3,1,\frac{3}{4}),
			& \text{2SC+s},\\[4pt]
			(3,3,\frac{3}{4}),
			& \text{CFL}.
		\end{cases}
	\end{aligned}
	\label{eq2}
\end{equation}

The thermodynamic quantities associated with the potential $\Omega$ are obtained from the standard relations,
\begin{equation}
	\begin{aligned}
		p=-\Omega,\quad
		n_{q}=-\frac{\partial\Omega}{\partial\mu},\quad
		n_{e}=-\frac{\partial\Omega}{\partial\mu_{e}},\quad
		\rho=\Omega+n_{q}\mu+n_{e}\mu_{e},
	\end{aligned}
	\label{eq3}
\end{equation}
where $p$, $\rho$, $n_{q}$ and $n_{e}$ denote the pressure, energy density, quark number density and electron number density, respectively.

To reduce the number of independent parameters entering the description, we introduce the interaction parameter in the following form:
\begin{equation}
	\eta=\frac{\xi_{2a}\Delta^{2}-\xi_{2b}m_{s}^{2}}
	{\sqrt{\xi_{4}a_{4}}},
	\label{eq4}
\end{equation}
which characterises the combined influence of the pairing gap and strange quark mass on the strongly interacting quark matter system \cite{Zhang1}. Employing Eqs.~\eqref{eq3} and \eqref{eq4}, the quark and electron number densities are obtained as:
\begin{equation}
	n_{q}=\frac{\xi_{4}a_{4}}{\pi^{2}}\mu^{3}
	+\frac{2\eta\sqrt{\xi_{4}a_{4}}}{\pi^{2}}\mu,
	\qquad
	n_{e}=\frac{\mu_{e}^{3}}{3\pi^{2}},
	\label{eq5}
\end{equation}
while the corresponding energy density takes the following form:
\begin{equation}
	\rho=\frac{3\xi_{4}a_{4}}{4\pi^{2}}\mu^{4}
	+\frac{\eta\sqrt{\xi_{4}a_{4}}}{\pi^{2}}\mu^{2}
	+\frac{\mu_{e}^{4}}{4\pi^{2}}+B_{g}.
	\label{eq6}
\end{equation}

Combining Eqs.~\eqref{eq1} and \eqref{eq6}, the pressure can be expressed directly in terms of the energy density, yielding the following nonlinear EoS:
\begin{equation}
	\begin{aligned}
		p=\frac{1}{3}(\rho-4B_{g})
		+\frac{4\eta^{2}}{9\pi^{2}}
		\left[
		-1+\sqrt{
			1+\frac{3\pi^{2}(\rho-B_{g})}{\eta^{2}}
		}
		\right].
	\end{aligned}
	\label{eq7}
\end{equation}
This relation incorporates the interaction effects through $\eta$, thereby providing a unified description of the 2SC, 2SC+s and CFL phases within the present parametrisation.

In the limiting case $\eta\rightarrow0$, Eq.~\eqref{eq7} recovers the conventional MIT bag model EoS for non-interacting quark matter,
\begin{equation}
	p=\frac{1}{3}(\rho-4B_{g}). \label{eq8}
\end{equation}
Conversely, in the strong-interaction limit $\eta\rightarrow\infty$, the EoS approaches,
\begin{equation}
	p=\rho-2B_{g}. \label{eq9}
\end{equation}
The latter limit corresponds to a substantially stiffer matter distribution, with the surface energy density reduced from $4B_{g}$ in the non-interacting limit to $2B_{g}$. Furthermore, the squared sound speed, $c_{s}^{2}=dp/d\rho$, evolves from $1/3$ in the MIT bag model limit towards unity in the asymptotic strong-interaction regime. Thus, the interaction parameter $\eta$ controls the stiffness of the quark matter EoS and its corresponding macroscopic stellar properties.

\section{Constructing the parameter space for different quark matter phases}\label{sec3} 
The parameter estimation in the case of quark matter relies primarily on the determination of energy per baryon $(\mathcal{E_{B}})$. In the present model, we have noted that Eqs.~(\ref{eq5}) and (\ref{eq6}) can be used to obtain the energy per quark $(\mathcal{E}_{q}=\frac{\rho}{n_{q}})$. Moreover, the quark $(n_{q})$ and baryon number densities $(n_{B})$ are related as, $n_{q}=\frac{1}{3}n_{B}$. For a self-bound matter, $\mathcal{E_{B}}$ is estimated at the zero pressure condition. In light of the above, we have shown the variations of $\mathcal{E_{B}}$ and $\mathcal{E}_{q}$ with colour superconductivity $(\Delta)$, across the three phases, for different choices of strange quark mass $(m_{s})$.  Notably, following the work of Madsen \cite{Madsen}, it has been well-established that stable strange matter exists in the range: $57.55\leq\,B_{g}\leq95.11~\mathrm{MeV/fm^{3}}$. Hence, for convenience, we have arbitrarily chosen $B_{g}=70~\mathrm{MeV/fm^{3}}$ as a representative value. We have also chosen $m_{s}\leq120\,\mathrm{MeV}$ throughout the calculations \cite{Tanabashi}. 
\begin{figure}[h]
	\centering
	\begin{minipage}{0.45\textwidth}
	\includegraphics[width=8cm]{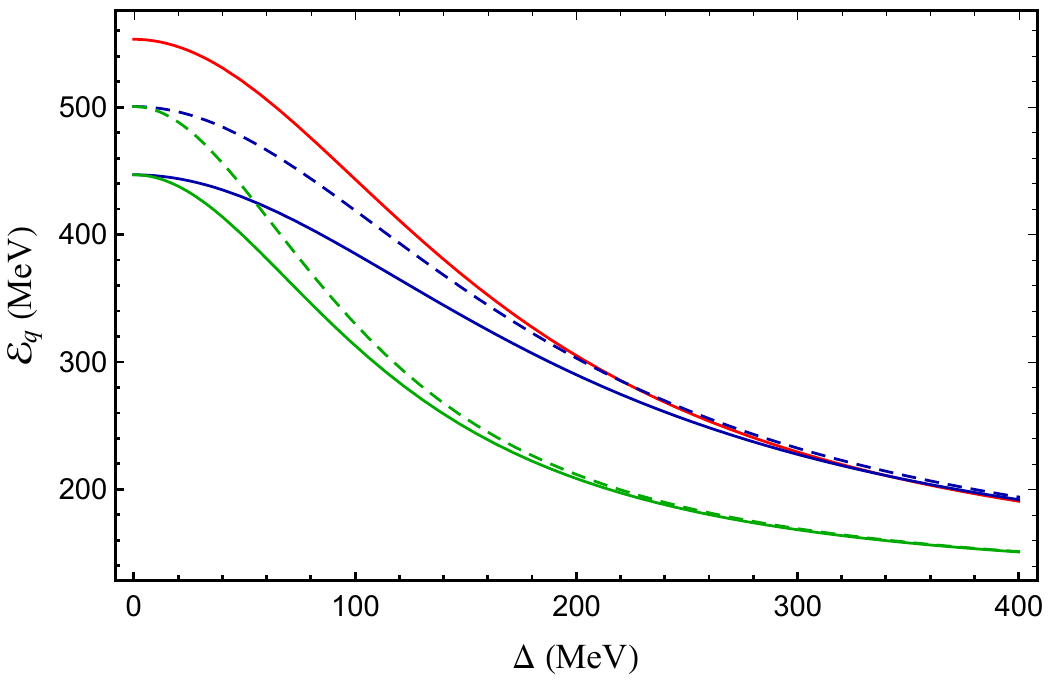}
	\subcaption{$\mathcal{E}_{q}$ vs. $\Delta$ plot.}
	\label{fig1}
	\end{minipage}
	\hfill
	\begin{minipage}{0.45\textwidth}
		\includegraphics[width=8cm]{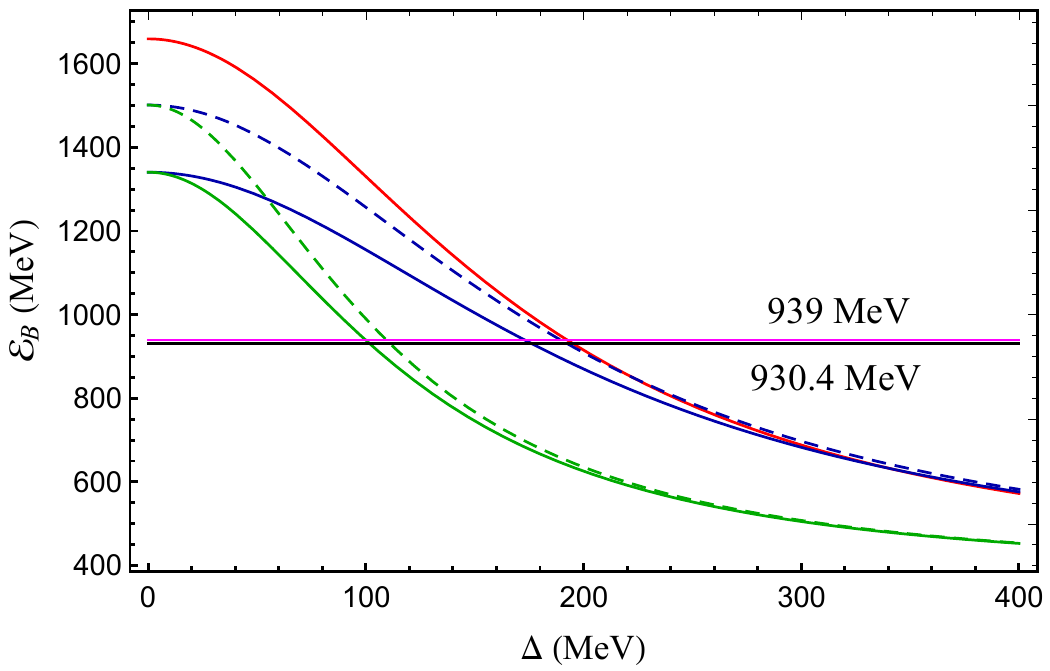}
		\subcaption{$\mathcal{E}_{B}$ vs. $\Delta$ plot.}
		\label{fig2}
	\end{minipage}
	\caption{\raggedright Here, red, blue and green lines represent $2SC$, $2SC+s$ and $CFL$ phases respectively. For $2SC+s$ and $CFL$ phases, the solid and dashed lines represent $m_{s}=80~\text{and}\,120\,\mathrm{MeV}$ respectively.}
	\label{fig1a}
\end{figure}

From Fig.~\ref{fig1a}, we infer the following:
\begin{itemize}
	\item $2SC$, $2SC+s$ and $CFL$ phases demonstrate a low energy per quark $(\mathcal{E}_{q})$. Under the influence of interacting quark matter EoS, superconducting phases and cooper pair formation may emerge, leading to a reduced thermodynamic potential and hence, a low value of energy per quark.  
	\item In $2SC+s$ and $CFL$ phases, the energy cost related to the strange quark component increases with increasing $m_{s}$. Although, the colour superconductivity lowers the energy through cooper pairing, the resulting energetics rely on the competition between the contribution of $m_{s}$ and the condensation energy of the respective pairing phases. The interplay among these aspects increases $\mathcal{E}_{q}$ with increasing $m_{s}$. 
	\item The parameter space is constructed from the study of energy per baryon $(\mathcal{E_{B}})$. The variation $\mathcal{E_{B}}$ vs $\Delta$ shows that we can primarily constrain the choice of $\Delta$ from $(\mathcal{E_{B}})_{^{56}Fe}=930.4\,\mathrm{MeV}$ benchmark, since $^{56}Fe$ is the most stable nucleus. Furthermore, the inclusion of $m_{s}$ imposes the metastability condition, i.e., the interior matter remains as a mixture of hadrons and quarks when $930.4<\mathcal{E_{B}}<939\,\mathrm{MeV}$, where the upper bound corresponds to the nucleonic mass \cite{Backes}. On the other hand, $\mathcal{E_{B}}>939\,\mathrm{MeV}$ points toward hadronic or an unstable quark matter assembly.	  
\end{itemize}

Based on the QM stability window as obtained from Fig.~\ref{fig2}, we summarise the critical bounds on $\Delta$ for the three phase, in Table~\ref{tab1}. 
\begin{table}[t]
	\centering
	\caption{Critical bounds on $\Delta\,(\mathrm{MeV})$.}
	\label{tab1}
	\begin{tabular}{ccccc}
		\hline
		\hline
		\multirow{2}{*}{Phases} & $m_{s}$ & Stable QM & Metastable QM & Unstable QM \\
		& $(\mathrm{MeV})$ & $(\mathcal{E_{B}}\leq930.4\,\mathrm{MeV})$ & $(930.4<\mathcal{E_{B}}<939\,\mathrm{MeV})$ & $(\mathcal{E_{B}}>939\,\mathrm{MeV})$ \\
		\hline
		$2SC$ & -- & $\Delta\geq195.18$ & -- & $\Delta<195.18$ \\
		\hline
		\multirow{2}{*}{$2SC+s$} & 80 & $\Delta\geq176.27$ & $173.08\leq\Delta<176.27$ & $\Delta<173.08$ \\
		& 120 & $\Delta\geq192.54$ & $189.62\leq\Delta<192.54$ & $\Delta<189.62$ \\
		\hline
		\multirow{2}{*}{CFL} & 80 & $\Delta\geq101.77$ & $99.93\geq\Delta<101.77$ & $\Delta<99.93$ \\
		& 120 & $\Delta\geq111.16$ & $109.48\leq\Delta<111.16$ & $\Delta<109.48$ \\
		\hline
		\hline
	\end{tabular}
\end{table}

From Table~\ref{tab1}, it must be noted that in case of udQM, $m_{s}$ is not relevant; whereas, we investigate the impact of $m_{s}$ on $2SC+s$ and $CFL$ phases. Moreover, with increasing $m_{s}$ the $\Delta$ windows between stable and metastable states become narrower. For $2SC+s$ and $CFL$ phases, the $\Delta$ window shrinks by 8.84\% and 9.09\%, respectively, when $m_{s}$ is increased from 80 to 120 MeV. Considering the parameter space, we have chosen $\Delta=200\,\mathrm{MeV}$ for the present analysis, which accommodates stable QM configurations across all three phases. 

\section{Maximum mass-radius determination}\label{sec4}
\begin{figure}[h]
	\centering
	\includegraphics[width=8cm]{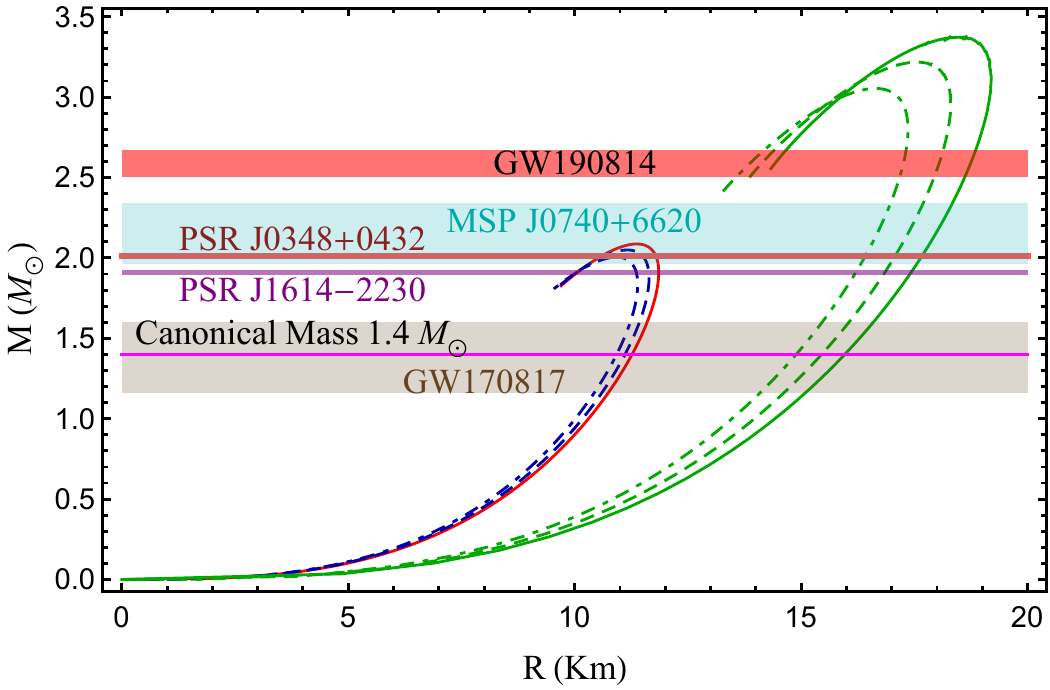}
	\caption{\raggedright Mass-radius diagram. Here, red, blue and green lines represent $2SC$, $2SC+s$ and $CFL$ phases respectively. For $2SC+s$ and $CFL$ phases, the solid, dashed and dotdashed lines represent $m_{s}=0,~80~\text{and}\,120\,\mathrm{MeV}$ respectively.}
	\label{fig3}
\end{figure}

The TOV equations \cite{Tolman,Oppenheimer} are a set of coupled equations involving mass and pressure gradients. In the general relativistic setting, they are written as: 
\begin{equation}
	\frac{dm(r)}{dr}=4\pi\,r^{2}\rho(r), \label{eq10} 
\end{equation}
and
\begin{equation}
	\frac{dp(r)}{dr}=-\Bigg(\frac{\rho(r)+p(r)}{r^{2}}\Bigg)\Bigg(m(r)+4\pi\,r^{3}p(r)\Bigg)\Bigg(1-\frac{2m(r)}{r}\Bigg)^{-1}. \label{eq11}
\end{equation}
Now, employing Eq.~(\ref{eq7}) and solving the set of Eqs.~(\ref{eq10}) and (\ref{eq11}), we generate the maximum mass-radius relationship. Notably, to ensure a physically viable configuration, we use the following boundary conditions: $m(r=0)=0,~p(r=0)=\mathrm{central\, pressure},~\rho(r=0)=\mathrm{central\, density}$ and $p(r=R)=0$, where $R$ is considered the surface of the star. Within the present framework, we have solved the TOV equations and the results are illustrated in Fig.~\ref{fig3}.  

From Fig.~\ref{fig3}, we note that apart from $2SC$ phase, the remaining $2SC+s$ and $CFL$ phases are affected by the presence of $m_{s}$. To clarify this scenario, we have extracted the maximum mass and the associated radius, for each phase, from Fig.~\ref{fig3} and summarised the values in Table~\ref{tab2}.
\begin{table}[h]
	\centering
	\caption{Tabulation of maximum mass and the associated radius for $2SC$, $2SC+s$ and $CFL$ phases, respectively.}
	\label{tab2}
	\begin{tabular}{cccc}
		\hline
		\hline
		Phase & Strange quark mass $(m_{s})$ & $\mathrm{M_{max}~(M_{\odot})}$ & R (Km)\\\hline
		$2SC$ & -- & 2.08 & 11.37 \\
		\hline
		\multirow{3}{*}{$2SC+s$} & 0 & 2.08 & 11.37 \\
		& 80 & 2.05 & 11.17\\
		& 120 & 2.00 & 10.93\\ \hline
		\multirow{3}{*}{$CFL$} & 0 & 3.37 & 18.44 \\
		& 80 & 3.22 & 17.56 \\
		& 120 & 3.05 & 16.64 \\
		\hline
		\hline
	\end{tabular}
\end{table} 

From Table~\ref{tab2}, it is evident that with increasing $m_{s}$ the maximum mass decreases, which is a well-known feature. It may be explained in the following way: with increasing $m_{s}$, the Fermi energy of quarks increases as the energy depends on mass and Fermi momenta of degenerate fermions. As $m_{s}$ increases, heavier quarks are accommodated into the system and the number density of quarks reduces for a given pressure, due to the enhanced energy cost related to massive quarks. Hence, a small number of quarks can be placed for given volume thereby causing a high energy density at higher baryon densities. This steeper increase is energy density may further disrupt the hydrostatic equilibrium, thereby accelerating the gravitational collapse. Consequently, the EoS becomes softer, resulting in a smaller maximum mass and corresponding radius. On the other hand, for a particular $m_{s}$, the maximum mass increases when one moves from $2SC+s$ to $CFL$ phase.

Furthermore, the colour-superconducting quark matter ($CFL$) phase can naturally emerge in supra-nuclear compact star cores through strong interactions and Cooper pairing. Since, the $CFL$ phase may be favoured over unpaired QM, it can offer a physically realistic description of the QM EoS \cite{Alford3}. Although increasing the strange quark mass $m_{s}$ softens the EoS in the present model, Table~\ref{tab2} shows that the $CFL$ phase still supports very massive configurations ($>3\,\mathrm{M_{\odot}}$). Fig.~\ref{fig3} also indicates that the resulting mass-radius relations are consistent with recent multi-messenger observations and GW constraints from massive pulsars $(\geq2\mathrm{M_{\odot}})$ and the lighter compact companions in GW events. Interestingly, the internal composition of compact stars up to $\leq2\,\mathrm{M_{\odot}}$ can be adequately explained on the basis of $2SC$ and $2SC+s$ phases, while $CFL$ matter can account for compact stars with masses extending up to the most massive compact object inferred from GW observation namely the lighter companion of GW190814, with a mass of $2.59^{+0.08}_{-0.09}\,\mathrm{M_{\odot}}$ \cite{Abbott2}. 

From Fig.~\ref{fig3}, we have predicted the radii of massive pulsars and GW events, for the three phases and the results are tabulated in Table~\ref{tab2a}.

\begin{table}[t!]
	\centering
	\caption{Radii prediction of recently observed massive pulsars and GW components from three phases.}
	\label{tab2a}
	\begin{tabular}{cccccc}
		\hline
		\hline
		\multirow{2}{*}{Compact star} & Estimated mass & Estimated radius & \multirow{2}{*}{Phase} & 	\multirow{2}{*}{$m_{s}$} & Predicted radius \\
		& $\mathrm(M_{\odot})$ & (Km) & & & (Km) \\ \hline
		\multirow{6}{*}{NS \cite{Capano}} & \multirow{6}{*}{1.4} & \multirow{6}{*}{$11.0^{+0.9}_{-0.6}$} & $2SC$ & -- & 11.27\\ 
		\cline{4-6}
		& & & \multirow{2}{*}{$2SC+s$} & 80 & 11.11 \\
		& & & & 120 & 10.93 \\
		\cline{4-6}
		 & & & \multirow{3}{*}{$CFL$} & 0 & 15.95\\
		 & & & & 80 & 15.42 \\
		 & & & & 120 & 14.81 \\
		\hline
		\multirow{6}{*}{PSR J1614-2230} & \multirow{6}{*}{$1.908^{+0.016}_{-0.016}$ \cite{Arzoumanian}} & \multirow{6}{*}{11-15 \cite{Demorest}} & $2SC$ & -- & 11.36 \\
		\cline{4-6}
		& & & \multirow{2}{*}{$2SC+s$} & 80 & 11.64 \\
		& & & & 120 & 11.36 \\
		\cline{4-6}
		& & & \multirow{3}{*}{$CFL$} & 0 & 17.41\\
		& & & & 80 &  16.84\\
		& & & & 120 & 16.21 \\
		\hline
		\multirow{6}{*}{PSR J0348+0432} & \multirow{6}{*}{$2.01^{+0.04}_{-0.04}$ \cite{Antoniadis}} & \multirow{6}{*}{--} & $2SC$ & -- & 11.79 \\
		\cline{4-6}
		& & & \multirow{2}{*}{$2SC+s$} & 80 & 11.50 \\
		& & & & 120 & -- \\
		\cline{4-6}
		& & & \multirow{3}{*}{$CFL$} & 0 & 17.65\\
		& & & & 80 & 17.07 \\
		& & & & 120 & 16.41 \\
		\hline
		\multirow{6}{*}{MSP 0740+6620} & \multirow{6}{*}{$2.14^{+0.20}_{-0.18}$ \cite{Cromartie}} & \multirow{6}{*}{--} & $2SC$ & -- & -- \\
		\cline{4-6}
		& & & \multirow{2}{*}{$2SC+s$} & 80 & --\\
		& & & & 120 & -- \\
		\cline{4-6}
		& & & \multirow{3}{*}{$CFL$} & 0 & 17.95 \\
		& & & & 80 & 17.33 \\
		& & & & 120 & 16.65 \\
		\hline
		\multirow{6}{*}{GW190814} & \multirow{6}{*}{$2.59^{+0.08}_{-0.09}$ \cite{Abbott2}} & \multirow{6}{*}{--} & $2SC$ & -- & -- \\
		\cline{4-6}
		& & & \multirow{2}{*}{$2SC+s$} & 80 & --\\
		& & & & 120 & -- \\
		\cline{4-6}
		& & & \multirow{3}{*}{$CFL$} & 0 & 18.75 \\
		& & & & 80 & 18.05 \\
		& & & & 120 & 17.26 \\
		\hline
		\hline
	\end{tabular}
\end{table} 

From Table~\ref{tab2a}, it is evident that $2SC$ and $2SC+s$ phases may be considered to be a viable description of interior matter for low-mass $(\leq\,2\mathrm{M_{\odot}})$ compact stars. On the other hand, in the context of high-mass $(\geq\,3\mathrm{M_{\odot}})$ objects, $CFL$ phase can provide the required interpretation. It must also be noted that $CFL$ phase predicts comparatively larger radii. Since definitive radii measurements are not yet available for some of the objects in Table~\ref{tab2a}, these predictions cannot be presently be ruled out. However, ongoing advancements in the observational capabilities are expected to restrain the radii of these objects. In that case, the model parameters may be recalibrated to maintain consistency with the observational constraints.

\section{Tidal deformability and tidal love number}\label{sec5}
The tidal Love number (TLN), conventionally denoted $k_{2}$, measures how strongly a compact astrophysical object is deformed by an external gravitational tidal field, expressed as the ratio of the induced quadrupole moment to the perturbing tidal potential. Complementing this, the dimensionless tidal deformability $(\Lambda)$ gauges how readily the star's surface is distorted by such a field. The two quantities are related, and the relation connects the star's internal structure to its tidal response as:
\begin{equation}
	k_{2}=\frac{3}{2}\Lambda\Big(\frac{M}{R}\Big)^{5}, \label{eq12}
\end{equation}
where $M$ and $R$ are the mass and radius of the object. As a starting point, we treat linear perturbations induced by an external quadrupolar tidal field \cite{Thorne}, so that the space-time metric takes the form:
\begin{equation}
	g_{\mu\nu}=g_{\mu\nu}^{0}+h_{\mu\nu}, \label{eq13}
\end{equation}
in which $h_{\mu\nu}$ encodes the linearised metric perturbations. Within the Regge-Wheeler formalism for static, even-parity $(\ell=2)$ perturbations \cite{Regge}, $h_{\mu\nu}$ is written as \cite{Hinderer}:
\begin{align}
	h_{\mu\nu}=diag\Big[-e^{2\nu(r)}H_{0}(r),e^{2\lambda(r)}H_{2}(r),r^{2}K(r),r^{2}sin^{2}\theta K(r)\Big]Y_{2m}(\theta,\phi). \label{eq14}
\end{align}
We then follow the procedure laid out by T. Hinderer \cite{Hinderer} to investigate the tidal deformation and the resulting TLN in the present setting. The starting point is the linearised Einstein field equations:
\begin{equation}
	\delta G_{\mu\nu} = 8\pi\delta T_{\mu\nu}.\label{eq15}
\end{equation}
Inserting the perturbed metric of Eq.~(\ref{eq13}) and the corresponding stress-energy perturbations into Eq.~(\ref{eq14}) gives a system of coupled differential equations for the metric perturbation functions. For a perfect fluid, the only non-zero energy-momentum perturbations are,
\begin{equation}
	\delta T^{0}_{0}=-\delta \rho=-\left(\frac{dp}{d\rho}\right)^{-1}\delta p,
	\qquad
	\delta T^{i}_{i}=\delta p. \label{eq16}	
\end{equation}
Taking the difference of the angular components of the perturbed Einstein equations, $\delta G^{\theta}_{\theta}-\delta G^{\phi}_{\phi}=0$, gives $H_{2}(r)=H_{0}(r)\equiv H(r)$. Furthermore, the mixed component $\delta G^{r}_{\theta}=0$ yields a relation between the perturbation function $(K(r))$ and the radial function $(H(r))$. Combining the angular field equations allows the pressure perturbation $(\delta\,p)$ to be eliminated. Subtracting the rr-component from tt-component of the perturbed Einstein equations produces a single decoupled second order differential equation for the radial metric perturbation $(H(r))$ in the static even-parity $(\ell=2)$ sector:
\begin{align}
	H^{\prime\prime}(r)+A_{1}H^{\prime}(r)+A_{2}H(r)=0, 
	\label{eq17}
\end{align}
where 
\begin{equation}
	A_{1}=\frac{1+e^{2\lambda}(1+4\pi\,r^2p-4\pi r^2\rho)}{r}, \label{eq18}
\end{equation}
and,
\begin{align}
	A_{2}=-\frac{1+4e^{2\lambda}+e^{4\lambda}}{r^2}+4\pi\,e^{2\lambda}(p+\rho)+\frac{4\pi\,e^{2\lambda}(p+\rho)}{c^2}
	-e^{4\lambda}r^2(8\pi p)^{2}-2e^{2\lambda}\{8\pi p(e^{2\lambda}-3)-8\pi\rho\}, \label{eq19}
\end{align}
with $c^{2}=dp/d\rho$ being the squared speed of sound. Outside the compact object, the geometry is described by the Schwarzschild solution. Applying the vacuum conditions $\rho=0$ and $p=0$, together with $e^{2\lambda}=\left(1-\frac{2M}{r}\right)^{-1}$, the master equation, Eq.~(\ref{eq17}), simplifies to the following second-order equation for $H(r)$:
\begin{equation}
	H^{\prime\prime}(r)
	+\frac{2(M-r)}{r(2M-r)}H^{\prime}(r)
	-\frac{2\left(2M^{2}-6Mr+3r^{2}\right)}
	{r^{2}(r-2M)^{2}}H(r)=0.
	\label{eq20}
\end{equation}
Its general solution can be written as:
\begin{align}
	H(r)=c_{1}\Bigg(\frac{r}{M}\Bigg)^{2}
	\Bigg(1-\frac{2M}{r}\Bigg)
	\Bigg[
	-\frac{M(M-r)(2M^{2}+6Mr-3r^{2})}
	{r^{2}(2M-r)^{2}}
	+\frac{3}{2}\ln\Bigg(\frac{r}{r-2M}\Bigg)
	\Bigg]
	+3c_{2}\Bigg(\frac{r}{M}\Bigg)^{2}
	\Bigg(1-\frac{2M}{r}\Bigg).
	\label{eq21}
\end{align}

At large radii, Eq.~(\ref{eq21}) behaves as:
\begin{equation}
	H(r)
	=
	\frac{8}{5}c_{1}\left(\frac{M}{r}\right)^{3}
	+\mathcal{O}\left(\left(\frac{M}{r}\right)^{4}\right)
	+3c_{2}\left(\frac{r}{M}\right)^{2}
	+\mathcal{O}\left(\frac{M}{r}\right).
	\label{eq22}
\end{equation}
Comparing this asymptotic form with the far-field limit of the metric, which contains both the external tidal field and the induced quadrupole moment, fixes the constants in the following form:
\begin{equation}
	c_{1}=\frac{15}{8}\frac{k\mathcal{E}}{M^{3}},
	\qquad
	c_{2}=\frac{1}{3}M^{2}\mathcal{E},
	\label{eq23}
\end{equation}
where $\mathcal{E}$ is the external quadrupolar tidal field and $k$ is the tidal deformability parameter. Lastly, requiring that the perturbation function and its first derivative be continuous across the stellar surface $(r=R)$ generates the dimensionless quadrupolar tidal Love number $(k_{2})$ in the form:
\begin{align}
	k_{2}=&\frac{8u^{5}}{5}(1-2u)^{2}[2+2u(g-1)-g]\times\Bigg[2u[6-3g+3u(5g-8)]+4u^{3}[13-11g+u(3g-2)+2u^{2}(1+g)]\nonumber\\&\quad+3(1-2u)^{2}[2-g+2u(g-1)]ln(1-2u)\Bigg]^{-1}, \label{eq24}
\end{align}
in which $u=\frac{M}{R}$ is the compactness and $g=\frac{RH'(R))}{H(R)}$ is obtained by numerically integrating the interior perturbation equation. We note that $g$ in Eq.~(\ref{eq24}) depends on the squared adiabatic speed of sound. Consequently, in a physically realistic system the solution can be altered by a phase transition, including the case where the surface density is finite. Imposing global charge neutrality together with the Gibbs phase-equilibrium conditions can lead to a smooth variation of pressure with energy density, so that even a first-order phase transition does not necessarily introduce a finite discontinuity in the energy density. The consequences of a discontinuous energy density profile for NS structure were studied by Damour and Nagar \cite{Damour}, who showed that a sufficiently large jump in energy density across the transition can substantially change the quadrupolar tidal Love number $k_{2}$. The sound-speed relation in the presence of a finite surface density can be written as:
\begin{equation}
	\frac{d\rho}{dp}=\frac{d\rho}{dp}\Bigg{|}_{p\neq\,p_{\text{d}}}+\Delta\,\rho\,\delta(p-p_{\text{d}}), \label{eq25}
\end{equation}
where $p_{\text{d}}$ is the pressure at the discontinuity and $\Delta\,\rho=\rho(p_{\text{d}}+0)-\rho(p_{\text{d}}-0)$ is the density jump associated with the finite surface density. The corresponding surface density corrected $g$ is then given by \cite{Postnikov}:
\begin{equation}
	g(r_{\text{d}}+\epsilon)=	g(r_{\text{d}}-\epsilon)-\frac{\rho(r_{\text{d}}+\epsilon)-\rho(r_{\text{d}}-\epsilon)}{\bar{\rho}}, \label{eq26}
\end{equation}
with $\epsilon\rightarrow0$, $\bar{\rho}=m(r_{\text{d}})/4\pi\,r_{\text{d}}^{3}$ the mean interior density, and $r_{\text{d}}$ the location of the discontinuity. Taking all of these effects into account, we computed $\Lambda$ and $k_{2}$ both without and with the finite surface density correction, and list the results in Table~\ref{tab3}. 
\begin{table*}[t!]
	\centering
	\caption{\raggedright Tabulation of tidal Love number and tidal deformability along with their finite surface density corrected values corresponding to the respective maximum mass points.}
	\label{tab3}
	\begin{tabular}{ccccccc}
		\hline
		\hline
		Phase & Strange quark mass $(m_{s})$ & $M_{max}~(\mathrm{M_{\odot}})$ & $k_{2}$ & $\Lambda$ & $(k_{2})_{cor}$ & $(\Lambda)_{cor}$\\
		\hline
		$2SC$ & -- & 2.08 & 0.0167847 & 7.69993 & 0.0500651 & 22.9671 \\
		\hline
		\multirow{3}{*}{$2SC+s$} & 0 & 2.08 & 0.0167847 & 7.69993 & 0.0500651 & 22.9671 \\ 
		& 80 & 2.05 & 0.0168058 & 7.72174 & 0.0501742 & 23.0535 \\
		& 120 & 2.00 & 0.016808 & 7.72406 & 0.0501858 & 23.0627 \\ \hline
		\multirow{3}{*}{$CFL$} & 0 & 3.37 & 0.0170129 & 7.98493 & 0.0515947 & 24.2158 \\
		& 80 & 3.22 & 0.0168772 & 7.81071 & 0.0506282 & 23.4306 \\
		& 120 & 3.05 & 0.0167921 & 7.71009 & 0.0501114 & 23.0087\\
		\hline
		\hline
	\end{tabular}
\end{table*}

\begin{figure}[h]
	\centering
	\includegraphics[width=8cm]{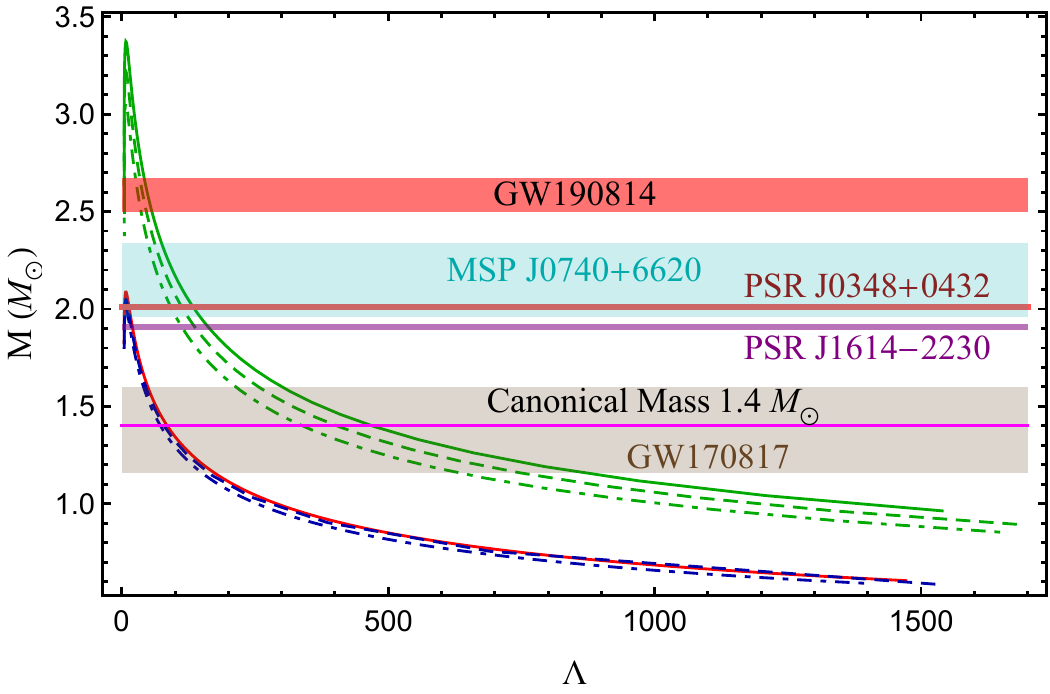}
	\caption{\raggedright $M-\Lambda$ diagram. Here, red, blue and green lines represent $2SC$, $2SC+s$ and $CFL$ phases respectively. For $2SC+s$ and $CFL$ phases, the solid, dashed and dotdashed lines represent $m_{s}=0,~80~\text{and}\,120\,\mathrm{MeV}$ respectively.}
	\label{fig4}
\end{figure}

Within the present model, we have shown the variation of tidal deformability with maximum mass in Fig.~\ref{fig4}. 

From Fig.~\ref{fig4}, we have noted one interesting feature: for $2SC+s$ phase, the EoS becomes softer with increasing $m_{s}$, and hence the structure is prone to deformability. Consequently, $\Lambda$ increases with $m_{s}$. However, the opposite nature is noted in case of $CFL$ phase. With increasing $m_{s}$, the interplay among the strong interaction parameters, $\Delta$ and $m_{s}$ may alter the dynamics which may resist deformation. Hence, $\Lambda$ decreases with $m_{s}$. 

During a binary inspiral, the tidal fields of the companion objects may introduce a mass quadrupole moment \cite{Damour1,Damour2} thereby accelerating the orbital evolution and merger process \cite{Flanagan}. The interior structure of compact objects and tidal deformation become particularly important when the orbital separation approaches the size of the components. The dimensionless parameter, $\Lambda$, is the linear response of an object to the external perturbation and quantifies the ratio between the mass quadrupole moment relative to the components' tidal field. It, therefore, remains a characteristic feature in NS-NS and/or NS-BH mergers. Consequently, GW observations remain one of the most precise methods to determine and constrain $\Lambda$. In this regard, the signal from the binary NS inspiral, termed GW170817 \cite{Abbott} has placed stringent constraints on $\Lambda$ showing that for a compact object with mass $1.4~\mathrm{M_{\odot}}$, $\Lambda\leq800$ considering low-spin priors and $\Lambda\leq1400$ for high-spin priors. Further analysis of GW170817 on the canonical mass of $1.4\,\mathrm{M_{\odot}}$ specified $\Lambda_{1.4}=190^{+390}_{-120}$ \cite{Abbott1}. It is evident from Fig.~\ref{fig4} that our proposed model is consistent with the $\Lambda_{1.4}$ bound across all three phases. We note that tidal deformability of compact stars up to $\leq2\,\mathrm{M_{\odot}}$ can be constrained using the $2SC$ and $2SC+s$ phases; while $CFL$ phase constrains $\Lambda$ up to $2.59^{+0.08}_{-0.09}\,\mathrm{M_{\odot}}$ \cite{Abbott2}. 
\begin{table*}[t!]
	\centering
	\caption{\raggedright Tabulation of tidal deformability along with its finite surface density corrected value for the three phases. }
	\label{tab4}
	\begin{tabular}{cccc}
		\hline
		\hline
		Phase & Strange quark mass $(m_{s})$ & $\Lambda_{1.4}$ & $(\Lambda_{1.4})_{cor}$\\
		\hline
		$2SC$ & -- & 86.17 & 583.18\\
		\hline
		\multirow{3}{*}{$2SC+s$} & 0 & 86.17 & 583.18 \\ 
		& 80 & 78.78 & 517.64 \\
		& 120 & 71.83 & 457.72 \\ \hline
		\multirow{3}{*}{$CFL$} & 0 & 475.24 & 5537.13\\
		& 80 & 412.36 & 4599.36 \\
		& 120 & 340.98 & 3585.81\\
		\hline
		\hline
	\end{tabular}
\end{table*} 

To further substantiate the results, we have obtained $\Lambda_{1.4}$ and $(\Lambda_{1.4})_{cor}$ from Fig.~\ref{fig4} for the three phases and the results are tabulated in Table~\ref{tab4}. Notably, the large gap between $\Lambda_{1.4}$ and $(\Lambda_{1.4})_{cor}$ is expected, since, at the interface, the mean density is close to the surface density and the uncorrected $k_{2}$ is strongly suppressed. We further note that with the surface-density correction, the $2SC$ and $2SC+s$ phases remain compatible with the $\Lambda_{1.4}=190^{+390}_{-120}$ \cite{Abbott1} bound, whereas the $CFL$ phase, owing to its much larger radius, exceeds it substantially; the only phase that reaches $3\,\mathrm{M_{\odot}}$ is thus the one disfavoured at $1.4\,\mathrm{M_{\odot}}$.
\section{Discussion}\label{sec6}
In the present work, we examine the role of perturbative QCD effects and colour superconducting phases in shaping the EoS of SIQM and assess their impact on the global properties of compact stars, particularly the maximum mass-radius configurations and tidal parameters relevant to GW observations. Within the IQM framework, the resulting EoS provides a common parametrisation for the $2SC$, $2SC+s$ and $CFL$ phases through a single interaction parameter, allowing a direct comparison of different pairing structures under identical thermodynamic assumptions. The model further connects microscopic interaction effects to observable macroscopic properties of compact stars, including mass-radius relations and tidal deformability.

The stability analysis based on the energy per baryon $(\mathcal{E_{B}})$ criterion demonstrates that colour superconductivity substantially enlarges the parameter space capable of supporting self-bound quark matter. We find that both the pairing gap $(\Delta)$ and strange quark mass $(m_{s})$ play crucial but competing roles. While the condensation energy associated with Cooper pairing lowers $\mathcal{E_{B}}$ and favours stability, $m_{s}$ increases the energy cost of the system. Consequently, the allowed superconducting parameter window becomes progressively narrower with increasing $m_{s}$, as evident from Table~\ref{tab1}. This behaviour is particularly evident in the $2SC+s$ and $CFL$ phases, where the admissible range of $\Delta$ decreases by 8.84\% and 9.09\%, respectively, as $m_{s}$ is raised from 80 to 120 MeV. Such sensitivity suggests that future constraints on strange quark dynamics may directly translate into restrictions on the allowed colour superconducting pairing strengths.

A notable outcome of the present construction is the appearance of a metastable region bounded by $930.4<\mathcal{E_{B}}\leq939\,\mathrm{MeV}$ \cite{Madsen,Backes}, corresponding to a mixed hadron-quark composition. The existence of this interval indicates that compact star interiors need not undergo an abrupt transition from purely hadronic matter to absolutely stable strange quark matter. Instead, an intermediate regime may naturally emerge, supporting hybrid compositions. This feature is particularly relevant in the context of modern NS observations, where evidence increasingly favours smooth or weakly first-order phase transitions at supranuclear densities.

The stellar structure calculations reveal a clear hierarchy among the three superconducting phases. The $2SC$ phase consistently generates stellar configurations with maximum masses close to $\sim\,2\,\mathrm{M_{\odot}}$, making it compatible with canonical massive pulsars but insufficient to explain the highest-mass compact objects, {\it viz.} the lighter companion of GW190814 $(2.59^{+0.08}_{-0.09}\,\mathrm{M_{\odot}})$ \cite{Abbott2}. Inclusion of strange quarks in the $2SC+s$ phase introduces additional softening of the EoS, slightly reducing the maximum supported mass. In contrast, the $CFL$ phase produces substantially stiffer stellar configurations and supports masses exceeding $3\,\mathrm{M_{\odot}}$. This stiffening arises from the more complete pairing pattern of the $CFL$ state, which efficiently modifies the pressure response of dense matter at high baryon densities. These results, as tabulated in Tables~\ref{tab2} and \ref{tab2a}, reinforce the long-standing expectation that the $CFL$ phase is energetically favoured at asymptotically high densities and may become relevant in the cores of the most massive compact stars.

An important feature of the present model is its consistency with present multimessenger constraints. The predicted maximum masses satisfy the lower bound imposed by massive radio pulsars (Fig.~\ref{fig3}), while the derived tidal deformabilities remain compatible with the constraints inferred from GW170817 (Fig.~\ref{fig4}). From Table~\ref{tab3}, it is evident that the finite-surface-density corrections produce only moderate quantitative modifications to the tidal Love numbers and deformabilities, indicating that the main physical conclusions remain robust against the treatment of the density discontinuity at the stellar surface. In particular, the corrected values continue to satisfy the $\Lambda_{1.4}$ constraint derived from GW observations as obtained in Table~\ref{tab4}. This stability is encouraging because it suggests that the inferred compact star properties primarily reflect the bulk behaviour of the quark matter EoS rather than technical details associated with surface matching conditions. 

The tidal deformability results further reveal a distinct phase dependence. For the $2SC+s$ phase, increasing the strange quark mass generally increases $\Lambda$, reflecting the enhanced susceptibility of the softer EoS to tidal distortion. Conversely, in the $CFL$ phase, increasing $m_{s}$ decreases $\Lambda$, illustrating the non-trivial interplay among pairing, strange quark contributions and interaction effects. In particular, the finite-surface-density corrected values continue to satisfy the $\Lambda_{1.4}=190^{+390}_{-120}$ constraint derived from GW observations for $2SC$ and $2SC+s$ phases. In contrast, the $CFL$ phase is strongly disfavoured by the tidal deformability constraint at $1.4\,\mathrm{M_{\odot}}$ owing to its substantially larger stellar radius. Nevertheless, it is the only phase capable of supporting a maximum mass of $\sim\,3\,\mathrm{M_{\odot}}$, highlighting the tension between the maximum mass requirement and the observational tidal deformability constraint. Since future GW measurements are expected to significantly reduce uncertainties in tidal deformability, these contrasting trends may provide a potentially observable signature capable of discriminating between different colour superconducting phases.

Another noteworthy result is the correlation between stellar mass and the preferred superconducting phase. The present analysis suggests that compact stars with masses below $\sim\,2\,\mathrm{M_{\odot}}$ can be adequately described within either the $2SC$ or $2SC+s$ scenarios, whereas objects approaching or exceeding $3\,\mathrm{M_{\odot}}$ favour $CFL$ matter. This separation opens the possibility that different populations of compact stars may probe different regions of the QCD phase diagram. If future observations confirm the existence of highly massive compact objects while simultaneously constraining their radii, $CFL$ quark matter may provide a natural explanation without requiring extreme parameter choices.

Several limitations should nevertheless be acknowledged. First, the treatment employs a phenomenological IQM framework rather than a fully microscopic calculation derived directly from QCD. Second, the colour superconducting gap is assumed to be density independent, whereas realistic pairing gaps are expected to vary with chemical potential. Third, the study neglects effects associated with strong magnetic fields, rotation, finite temperature, mixed phases and possible vector interactions, each of which can alter both the stiffness of the EoS and the resulting astrophysical observables. The incorporation of these effects represents a natural extension of the present work.

Overall, the analysis demonstrates that perturbatively corrected IQM combined with colour superconductivity provides a viable and observationally consistent description of dense matter. The framework simultaneously accommodates stable self-bound quark matter, massive compact stars and current GW constraints while offering distinct predictions for different superconducting phases. Notably, Xie et al. \cite{Xie}, recently, constrained the unified EoS parameters statistically, whereas we present explicit stellar sequences for each phase, including surface density corrected tidal Love numbers, as a baseline for dark-matter-admixed/hybrid configurations. Future measurements of radii, tidal deformabilities and post-merger GW signals may therefore provide a powerful means of distinguishing between $2SC$, $2SC+s$ and $CFL$ matter and, ultimately, probing the realisation of colour superconductivity in the interiors of compact stars.
\section*{Acknowledgements} DB is thankful to the Department of Science and Technology (DST), Govt. of India, for providing the fellowship vide no:  DST/INSPIRE Fellowship/2021/IF210761. I. L. thanks the Funda\c{c}\~ao para a Ci\^{e}ncia e Tecnologia (FCT), Portugal, for the financial support to the Centre for Astrophysics and Gravitation (CENTRA/IST/ULisboa) through grant No. UID/PRR/00099/2025 (10.54499/UID/PRR/00099/2025) and grant No. UID/00099/2025 (10.54499/UID/00099/2025). PKC gratefully acknowledges support from IUCAA, Pune, India under Visiting Associateship programme.


\begin{thebibliography}{100}
	\bibitem{Annala} E. Annala et al., Evidence for quark-matter cores in massive neutron stars, Nat. Phys. {\bf 16}, 907 (2020) [\url{arXiv:1903.09121 [astro-ph.HE]}]. 
	\bibitem{Baym} G. Baym et al., From hadrons to quarks in neutron stars: a review, Rep. Prog. Phys. {\bf 81}, 056902 (2018) [\url{arXiv:1707.04966 [astro-ph.HE]}].
	\bibitem{Most} E. R. Most et al., Signatures of quark-hadron phase transitions in general-relativistic neutron-star mergers, Phys. Rev. Lett. {\bf 122}, 061101 (2019) [\url{arXiv:1807.03684 [astro-ph.HE]}].
	\bibitem{Lattimer} J. M. Lattimer and M. Prakash, The Physics of Neutron Stars, Science {\bf 304}, 536 (2004) [\url{arXiv:astro-ph/0405262}].
	\bibitem{Bauswein} A. Bauswein et al., Identifying a first-order phase transition in neutron star mergers through gravitational waves, Phys. Rev. Lett. {\bf 122}, 061102 (2019) [\url{arXiv:1809.01116 [astro-ph.HE]}].
	\bibitem{Haensel} P. Haensel, A. Y. Potekhin, and D. G. Yakovlev, {\it Neutron Stars 1: Equation of State and Structure} (Springer, New York, 2007).
	\bibitem{Itoh} N. Itoh, Quark Matter May Not Be Strange, Prog. Theor. Phys. {\bf 44}, 291 (1970) [\url{doi:10.1143/PTP.44.291}].
	\bibitem{Bodmer} A. R. Bodmer, Collapsed nuclei, Phys. Rev. D 4 (1971) 1601 [\url{DOI: https://doi.org/10.1103/PhysRevD.4.1601}].
	\bibitem{Witten} E. Witten, Cosmic separation of phases, Phys. Rev. D {\bf 30}, 272 (1984) [\url{DOI:https://doi.org/10.1103/PhysRevD.30.272}].
	\bibitem{Farhi} E. Farhi, and R. L. Jaffe, Strange matter, Phys. Rev. D {\bf 30}, 2379 (1984) [\url{doi: 10.1103/PhysRevD.30.2379}].
	\bibitem{Chodos} A. Chodos et al., New extended model of hadrons, Phys. Rev. D \textbf{9}, 3471 (1974) [\url{https://doi.org/10.1103/PhysRevD.9.3471}].
	\bibitem{Kettner} Ch. Kettner, F. Weber, M. K. Weigel, and N. K. Glendenning, Structure and stability of strange and charm stars at finite temperatures, Phys. Rev. D \textbf{51}, 1440 (1995) [\url{https://doi.org/10.1103/PhysRevD.51.1440}].
	\bibitem{Brilenkov} M. Brilenkov, M. Eingorn, L. Jenkovszky, A. Zhuk, Dark matter and dark energy from quark bag model, J. Cosmol. Astropart. Phys. \textbf{08}, 002 (2013) [\url{arXiv:1304.7521 [astro-ph.CO]}].
	\bibitem{Paulucci} L. Paulucci and J. E. Horvath, Strange quark matter fragmentation in astrophysical events, Phys. Lett. B \textbf{733}, 164 (2014) [\url{arXiv:1405.1777 [astro-ph.HE]}].
	\bibitem{Lugones1} G. Lugones and J. D. V. Arba\~nil, Compact stars in the braneworld: A new branch of stellar configurations with arbitrarily large mass, Phys. Rev. D {\bf 95}, 064022 (2017) [\url{arXiv:1702.07824 [gr-qc]}].
	\bibitem{Perez-Garcia} M. A. Perez-Garcia, J. Silk, and J. R. Stone, Dark Matter, Neutron Stars, and Strange Quark Matter, Phys. Rev. Lett. {\bf 105}, 141101 (2010) [\url{arXiv:1007.1421 [astro-ph.CO]}]. 
	\bibitem{Madsen} J. Madsen, {\it Physics and Astrophysics of Strange Quark Matter}, Lect. Notes Phys. {\bf 516}, 162 (1999) [\url{arXiv:astro-ph/9809032}].
	\bibitem{Alcock} C. Alcock, E. Farhi, and A. Olinto, STRANGE STARS, Astrophys. J. {\bf 310}, 261 (1986) [\url{10.1086/164679}].
	\bibitem{Holdom} B. Holdom, J. Ren and C. Zhang, Quark matter may not be strange, Phys. Rev. Lett. {\bf 120}, 222001 (2018) [\url{arXiv:1707.06610[hep-ph]}].
	\bibitem{Zhang} C. Zhang, Probing up-down quark matter via gravitational waves Phys. Rev. D {\bf 101}, 043003 (2020) [\url{arXiv:1908.10355 [astro-ph.HE]}].
	\bibitem{Wang} Q. Wang, C. Shi and S. H. Zong, Non-strange quark stars from NJL model with proper-time regularisation, Phys. Rev. D {\bf 100}, 123003 (2019) [\url{arXiv:1908.06558 [hep-ph]}].
	\bibitem{Zhao} T. Zhao et al., Phys. Rev. D {\bf 100}, 043018 (2019) [\url{arXiv:1904.09744v3 [nucl-th]}].
	\bibitem{Xia} C. J. Xia et al., Supercritically charged objects and electron-positron pair creation, Phys. Rev. D {\bf 101}, 103031 (2020) [\url{arXiv:2001.03531 [nucl-th]}].
	\bibitem{Piotrowski} L. W. Piotrowski et al., Limits on the Flux of Nuclearites and Other Heavy Compact Objects from the Pi of the Sky Project, Phys. Rev. Lett. {\bf 125}, 091101 (2020) [\url{arXiv:2008.01285[astro-ph.HE]}].
	\bibitem{Zhou} E. P. Zhou, X. Zhou and A. Li, Constraints on interquark interaction parameters with GW170817 in a binary strange star scenario, Phys. Rev. D {\bf 97}, 083015 (2018) [\url{arXiv:1711.04312 [astro-ph.HE]}].
	\bibitem{Burgio} G. F. Burgio et al., Are small radii of compact stars ruled out by GW170817/AT2017gfo?, Astrophys. J. {\bf 860}, 139 (2018) [\url{arXiv:1803.09696 [astro-ph.HE]}].
	\bibitem{Roupas} Z. Roupas, G. Panotopoulos and I. Lopes, QCD color superconductivity in compact stars: color-flavor locked quark star candidate for the gravitational-wave signal GW190814, Phys. Rev. D {\bf 103}, 083015 (2021) [\url{arXiv:2010.11020 [astro-ph.HE]}].
	\bibitem{Horvath} J. E. Horvath and P. H. R. S. Moraes, Modeling a $2.5\,\mathrm{M_{\odot}}$ compact star with quark matter, Int. J. Mod. Phys. D {\bf 30}, 2150016 (2021) [\url{https://doi.org/10.1142/S0218271821500164}].
	\bibitem{Kovacs} Z. Kovacs, K. S. Cheng and T. Harko, Can stellar mass black holes be quark stars?, Mon. Not. Roy. Astron. Soc. {\bf 400}, 1632 (2009) [\url{arXiv:0908.2672 [astro-ph.HE]}].
	\bibitem{Ren} J. Ren and C. Zhang, Quantum nucleation of up-down quark matter and astrophysical implications, Phys. Rev. D {\bf 102}, 083003 (2020) [\url{arXiv:2006.09604 [hep-ph]}].
	\bibitem{Zhang1} C. Zhang and R. B. Mann, Unified Interacting Quark Matter and its Astrophysical Implications, Phys. Rev. D {\bf 103}, 063018 (2021) [\url{arXiv:2009.07182 [astro-ph.HE]}].
	\bibitem{Cao} Z. Cao et al., GW190814: Circumstantial Evidence for Up-Down Quark Star, Phys. Rev. D {\bf 106}, 083007 (2022) [\url{arXiv:2009.00942 [astro-ph.HE]}].
	\bibitem{Fraga} E. S. Fraga, R. D. Pisarski and J. Schaffner-Bielich, Small, Dense Quark Stars from Perturbative QCD, Phys. Rev. D {\bf 63}, 121702 (2001) [\url{arXiv:hep-ph/0101143}].
	\bibitem{Fraga1} E. S. Fraga, A. Kurkela and A. Vuorinen, Interacting quark matter equation of state for compact stars, Astrophys. J. Lett. {\bf 781}, L25 (2014) [\url{arXiv:1311.5154 [nucl-th]}].
	\bibitem{Alford} M. G. Alford, K. Rajagopal and F. Wilczek, Color-flavor locking and chiral symmetry breaking in high density QCD, Nucl. Phys. B {\bf 537}, 443 (1999) [\url{https://doi.org/10.1016/S0550-3213(98)00668-3}].
	\bibitem{Rajagopal} K. Rajagopal and F. Wilczek, Enforced Electrical Neutrality of the Color-Flavor Locked Phase, Phys. Rev. Lett. {\bf 86}, 3492 (2001) [\url{arXiv:hep-ph/0012039}].
	\bibitem{Lugones} G. Lugones and J. E. Horvath, Color-flavor locked strange matter, Phys. Rev. D {\bf 66}, 074017 (2002) [\url{arXiv:hep-ph/0211070}].
	\bibitem{Abbott2} R. Abbott et al. (The LIGO Scientific Collaboration, the Virgo Collaboration), GW190814: Gravitational Waves from the Coalescence of a 23 $\mathrm{M_{\odot}}$ Black Hole with a 2.6 $\mathrm{M_{\odot}}$ Compact Object, Astrophys. J. Lett. {\bf 896}, L44 (2020) [\url{arXiv:2006.12611 [astro-ph.HE]}].
	\bibitem{Abbott} B. P. Abbott and R. Abbott (LIGO Scientific Collaboration and Virgo Collaboration), GW170817: Observation of Gravitational Waves from a Binary Neutron Star Inspiral, Phys. Rev. Lett. {\bf 119}, 161101 (2017) [\url{arXiv:1710.05832 [gr-qc]}]. 
	\bibitem{Xie} W.-J. Xie et al., Bayesian constraints on quark stars from multi-messenger observations, Phys. Rev. D {\bf 114}, 023016 (2026) [\url{arXiv:2506.22781 [astro-ph.HE]}].
	\bibitem{Pretel} J. M. Z. Pretel et al., Effects of anisotropic pressure on interacting quark star structure, Phys. Lett. B {\bf 848}, 138375 (2024) [\url{arXiv:2311.18770 [gr-qc]}].
	\bibitem{Tangphati} T. Tangphati et al., Interacting quark star with pressure anisotropy and recent astrophysical observations, Chin. J. Phys. {\bf 91}, 392 (2024) [\url{https://doi.org/10.1016/j.cjph.2024.07.019}].
	\bibitem{Bombaci} I. Bombaci et al., Was GW190814 a black hole-strange quark star system?, Phys. Rev. Lett. {\bf 126}, 162702 (2021) [\url{arXiv:2010.01509 [nucl-th]}]. 	
	\bibitem{Alford1} M. Alford and K. Rajagopal, Absence of two-flavor color-superconductivity in compact stars, J. High Energy Phys. {\bf 0206}, 031 (2002) [\url{arXiv:hep-ph/0204001}].
	\bibitem{Alford2} M. Alford et al., Hybrid stars that masquerade as neutron stars, Astrophys. J. {\bf 629}, 969 (2005) [\url{arXiv:nucl-th/0411016}].
	\bibitem{Weissenborn} S. Weissenborn et al., Quark Matter In Massive Compact Stars, Astrophys. J. Lett. {\bf 740}, L14 (2011) [\url{arXiv:1102.2869[astro-ph.HE]}].
	\bibitem{Tanabashi} M. Tanabashi et al., Review of Particle Physics, Phys. Rev. D {\bf 98}, 030001 (2018) [\url{DOI: https://doi.org/10.1103/PhysRevD.98.030001}]. 
	\bibitem{Backes} B. C. Backes et al., Density-dependent quark mass model revisited: Thermodynamic consistency, stability windows and stellar properties, J. Phys. G: Nucl. Part. Phys. {\bf 48}, 055104 (2021) [\url{DOI 10.1088/1361-6471/abc6e9}].
	\bibitem{Tolman} R. C. Tolman, Static Solutions of Einstein's Field Equations for Spheres of Fluid, Phys. Rev. {\bf 55}, 364 (1939) [\url{DOI: https://doi.org/10.1103/PhysRev.55.364}].
	\bibitem{Oppenheimer} J. R. Oppenheimer and G. M. Volkoff, On massive neutron cores, Phys. Rev. {\bf 55}, 374 (1939) [\url{DOI: https://doi.org/10.1103/PhysRev.55.374}].
	\bibitem{Alford3} M. Alford and S. Reddy, Compact stars with color superconducting quark matter, Phys. Rev. D {\bf 67}, 074024 (2003) [\url{arXiv:nucl-th/0211046}].
	\bibitem{Capano} C. D. Capano et al., Stringent constraints on neutron-star radii from multimessenger observations and nuclear theory, Nat. Astron. {\bf 4}, 625 (2020) [\url{arXiv:1908.10352 [astro-ph.HE]}].
	\bibitem{Arzoumanian} Z. Arzoumanian et al., The NANOGrav 11-year Data Set: High-precision Timing of 45 Millisecond Pulsars,  Astrophys. J. Suppl. Ser. {\bf 235}, 37 (2018) [\url{arXiv:1801.01837 [astro-ph.HE]}]. 
	\bibitem{Demorest} P. B. Demorest et al., Shapiro delay measurement of a two solar mass neutron star, Nature {\bf 467}, 1081 (2010) [\url{arXiv:1010.5788 [astro-ph.HE]}].
	\bibitem{Antoniadis} J. Antoniadis et al., A Massive Pulsar in a Compact Relativistic Binary, Science {\bf 340}, 448 (2013), [\url{arXiv:1304.6875[astro-ph.HE]}].
	\bibitem{Cromartie} H. T. Cromartie et al., Relativistic Shapiro delay measurements of an extremely massive millisecond pulsar, Nat. Astron. {\bf 4}, 72 (2020), [\url{arXiv:1904.06759[astro-ph.HE]}].
	\bibitem{Thorne} K. S. Thorne and A. Campolattaro, Non-radial pulsation of general-relativistic stellar models. I. Analytic analysis for $L\geq2$, Astrophys. J. {\bf 149}, 591 (1967).
	\bibitem{Regge} T. Regge and J. A. Wheeler, Stability of a Schwarzschild Singularity, Phys. Rev. {\bf 108}, 1063 (1957) [\url{DOI: https://doi.org/10.1103/PhysRev.108.1063}].
	\bibitem{Hinderer} T. Hinderer, Tidal Love numbers of neutron stars, Astrophys. J. {\bf 677}, 1216 (2008) [\url{arXiv:0711.2420 [astro-ph]}].
	\bibitem{Damour} T. Damour and A. Nagar, The Effective One Body description of the Two-Body problem, (ArXive-prints(2009)) [\url{arXiv:0906.1769 [gr-qc]}].
	\bibitem{Postnikov} S. Postnikov, M. Prakash and J. M. Lattimer, Tidal Love Numbers of Neutron and Self-Bound Quark Stars, Phys. Rev. D {\bf 82}, 024016 (2010) [\url{arXiv:1004.5098 [astro-ph.SR]}].
	\bibitem{Damour1} T. Damour, Gravitational radiation and the motion of compact bodies, Lect. Notes Phys. {\bf 124}, 59 (1983).
	\bibitem{Damour2} T. Damour, M. Soffel, and C.-m. Xu, General-relativistic celestial mechanics. II. Translational equations of motion, Phys. Rev. D {\bf 45}, 1017 (1992) [\url{https://doi.org/10.1103/PhysRevD.45.1017}].
	\bibitem{Flanagan} E. E. Flanagan and T. Hinderer, Constraining neutron star tidal Love numbers with gravitational wave detectors, Phys. Rev. D {\bf 77}, 021502 	(2008) [\url{arXiv:0709.1915 [astro-ph]}].
	\bibitem{Abbott1} B. P. Abbott et al. (The LIGO Scientific Collaboration and the Virgo Collaboration), GW170817: Measurements of Neutron Star Radii and Equation of State, Phys. Rev. Lett. {\bf 121}, 161101 (2018) [\url{arXiv:1805.11581 [gr-qc]}].
\end{thebibliography}
\end{document}